\documentclass[sigconf]{acmart}

\AtBeginDocument{%
}
\begin{document}

\title{Toward Efficient LLM Agents for Emulator-Based Network Experiment Automation}

\author{Chenguang Du}
\authornote{Chenguang Du and Chang Liu contributed equally to this work.}
\email{ducg@zgclab.edu.cn}
\affiliation{%
  \institution{Zhongguancun Laboratory}
  \city{Beijing}
  \country{China}
}

\author{Chang Liu}
\authornotemark[1]
\email{liuchang23@mails.tsinghua.edu.cn}
\affiliation{%
  \institution{Tsinghua University}
  \city{Beijing}
  \country{China}
}

\author{Lei Zhang}
\email{zhanglei@zgclab.edu.cn}
\affiliation{%
  \institution{Zhongguancun Laboratory}
  \city{Beijing}
  \country{China}
}

\author{Yong Cui}
\authornote{Corresponding author.}
\email{cuiyong@tsinghua.edu.cn}
\affiliation{%
  \institution{Tsinghua University}
  \city{Beijing}
  \country{China}
}

\begin{abstract}
Agent-driven scientific experimentation is emerging across domains such as chemistry, biology, and materials, yet each tool class imposes its own execution discipline. Network experimentation requires more than one-shot topology or configuration synthesis: an experimenter must plan a task, operate a live and evolving network, interpret feedback, refine intermediate state, and validate the resulting behavior.
This poster presents a \textbf{Network Experimentation Harness} for emulator-backed network experiments, helping LLM agents  operate across these stateful workflows.
The Harness pairs a semantic action interface with reusable experimentation skills to handle sequencing, timing, and verification that a careful experimenter would perform by hand.
A preliminary study on GNS3-based network protocol experiments shows that this approach reduces wall-clock time by 47\% and 37\%, and token use by 81\% and 76\%, on average versus raw GNS3 access and a Python wrapper (GNS3Fy), respectively.
\end{abstract}
 



\maketitle
 
\section{Introduction}
 
Agent-driven scientific experimentation, \emph{Agentic Science}~\cite{wei2025agentic}, is emerging as the next phase of AI for Science, with notable progress in chemistry, biology, and materials; each tool class, however, imposes its own execution discipline.
Network experimentation is fundamental for understanding, validating, and studying networked systems.
It translates an experimental question into an executable setting, steers the system through controlled changes, and evaluates observed behavior against the intended network property---a process that is labor-intensive across design, operation, and validation.
We focus on emulator-backed network experiments, where agents must operate live emulated devices, consoles, links, and captures, and ask: \emph{can LLM agents efficiently automate such experiments?}
 
To make this concrete, we give LLM agents raw GNS3 access, including a REST API\footnote{\url{https://gns3-server.readthedocs.io/}} for topology, lifecycle, and fault injection plus Telnet consoles for protocol configuration. We evaluate them on four tasks spanning static routing, multi-area OSPF, ACL policy verification, and link-failure analysis with packet capture.
Raw access proves markedly inefficient: agents conflate controller and compute endpoints, issue commands before devices finish booting, and invoke operations unsupported by the target node type.
 
This reflects a structural gap. An LLM agent selects its next action from available context, whereas network experimentation is grounded in evolving system states with valid actions and observable conditions shaped by heterogeneous network objects.
Prior work advances individual ingredients such as generating configurations with feedback~\cite{liu2025cegs} or injecting external knowledge~\cite{zhang2024interactive}, but each addresses one ingredient in isolation, leaving the agent to sequence a complete, stateful experiment over a live emulator.
 
We propose a \textbf{Network Experimentation Harness} \footnote{Code: \url{https://github.com/AutoNetResearch/GNS3-MCP-Adapter}} with two components: a semantic action interface that abstracts low-level emulator operations, and a set of network experimentation skills that encode reusable experiment-level know-how for planning, execution, and validation.
Our prototype reduces wall-clock time by 47\% / 37\% and token use by 81\% / 76\% on average versus Raw API and GNS3Fy\footnote{\url{https://davidban77.github.io/gns3fy/}} baselines.
 
\section{Design}
 
\begin{figure}[t]
  \centering
  \includegraphics[width=1\linewidth]{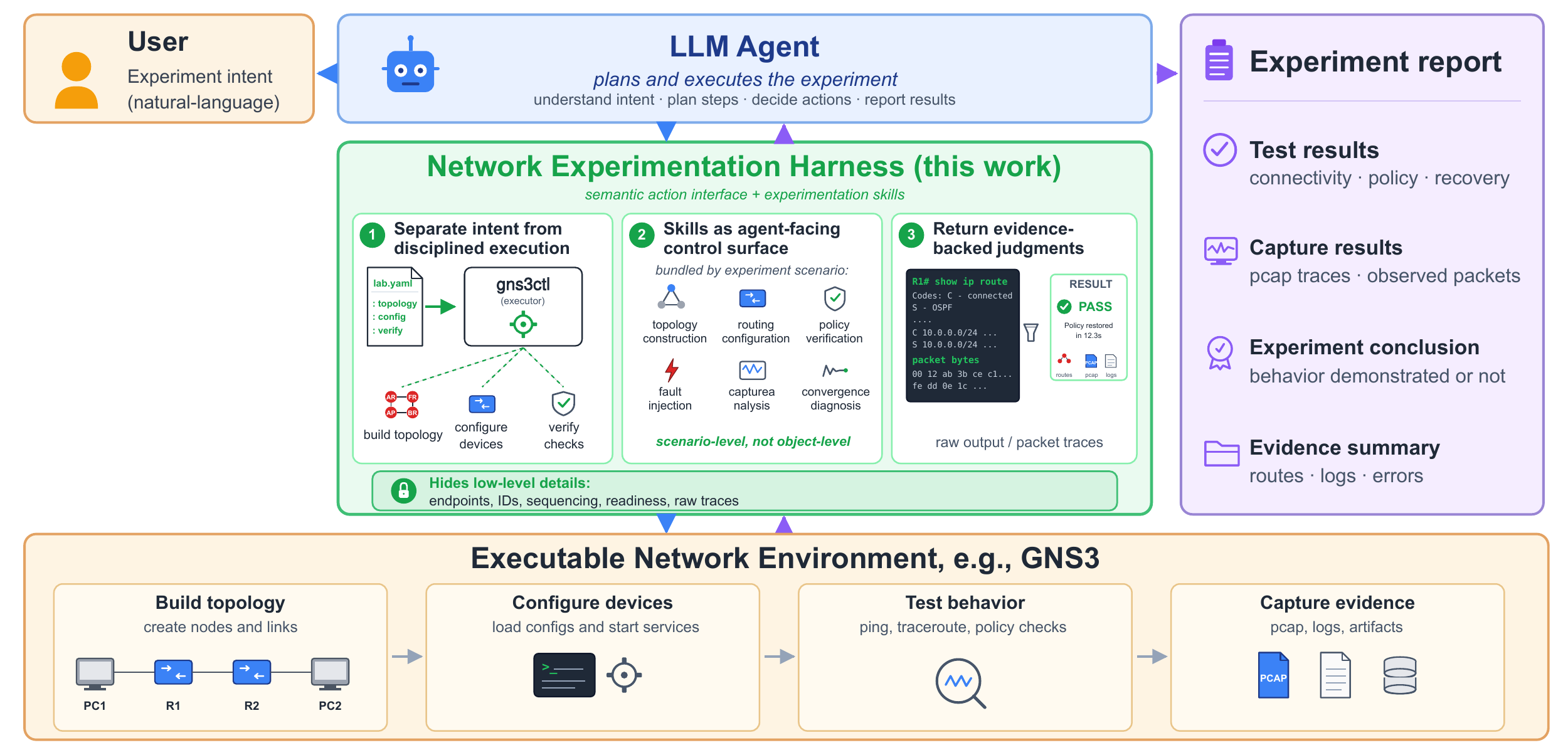}
  \caption{Workflow for LLM-Driven Network Experiments.}
  \Description{A diagram showing a user giving an experiment intent to an LLM agent, which interacts with a Network Experimentation Harness that separates intent from disciplined execution, organizes skills as an agent-facing control surface, and returns evidence-backed judgments rather than raw output. The harness drives an executable network environment such as GNS3 and produces an experiment report with test results, captures, conclusions, and evidence summaries.}
  \label{fig:architecture}
  \vspace{-0.4cm}
\end{figure}

Figure~\ref{fig:architecture} shows our prototype Harness for emulator-backed network experiments. A network experiment is a workflow, not an API call, yet raw APIs and SDKs leave its sequencing, timing, and verification to the agent. The Harness lifts these responsibilities through three agent-system design principles, embodied jointly by its semantic action interface and reusable skill library.
 
\textbf{Separate intent from disciplined execution.}
The agent should specify \emph{what} experiment to run, not \emph{how} each step is sequenced. The Harness turns a declarative specification of topology, configuration, and verification goals into a guarded procedure that handles ordering, readiness waits, and evidence recording on its behalf. For example, \texttt{gns3ctl topology apply --file lab.yaml} drives the build-and-verify loop from one declaration, sparing the agent from scripting retries or interpreting transient states.
 
\textbf{Treat skill organization as agent-facing control surface.}
We organize skills by recurring task scenarios (e.g., topology setup, fault injection) rather than by emulator object categories such as nodes or links. The agent retrieves only the skills relevant to the current workflow, narrowing its action space and context footprint. For example, A fault-injection skill bundles link suspend/resume, capture start/stop, and isolation/recovery checks into one workflow with a canonical example, sparing the agent from stitching the procedure together itself.
 
\textbf{Return evidence-backed judgments, not raw traces.}
The Harness summarizes execution as concise pass/fail judgments and diagnoses, while persisting raw routes, logs, and packet captures as side evidence on disk. For example, a capture workflow yields a pcap file path plus a one-line readiness flag rather than streaming raw frames back through the agent. The agent thus reasons over conclusions instead of parsing noisy output, while results remain fully auditable.

Together, these principles span the execution, knowledge, and feedback layers of an agent system, with the potential to extend beyond GNS3 to other emulators and testbeds.

\section{Experiments and Analysis}
 
We compare three agent--network interfaces on GNS3-based experiments:
\emph{Raw API} (GNS3 REST/console with documentation),
\emph{GNS3Fy} (a Python wrapper over the same endpoints),
and \emph{Harness} (ours, a semantic interface with reusable skills).
All runs use Codex with GPT-5.5 at medium reasoning effort.
Table~\ref{tab:tasks} defines four tasks of increasing operational complexity; we report wall-clock time and total tokens, averaged over five runs per task (Table~\ref{tab:results}).
 
\begin{table}[t]
  \caption{Benchmark task suite.}
  \label{tab:tasks}
  \centering
  \scriptsize
  \setlength{\tabcolsep}{3pt}
  \resizebox{\columnwidth}{!}{%
  \begin{tabular}{@{}lp{0.26\columnwidth}p{0.24\columnwidth}p{0.17\columnwidth}p{0.21\columnwidth}@{}}
    \toprule
    Task & Contrast role & Scale & Protocol / op. & Verification focus \\
    \midrule
    T1 & Baseline (cross-LAN routing) & 2 hosts / 2 routers / 3 links & Static routing & Route source; cross-LAN pings \\
    T2 & + scale/control plane (vs.\ T1) & 4 hosts / 6 routers + 2 switches / 12 links & Multi-area OSPF & Slot/WIC setup; OSPF Full adjacency \\
    T3 & + policy/negative checks (vs.\ T2) & 4 hosts / 6 routers + 2 switches / 12 links & OSPF + eBGP + ACL & BGP established; allow/deny pings \\
    T4 & + fault/capture ops (vs.\ T2) & 4 hosts / 6 routers + 2 switches / 12 links & OSPF + link ops + capture & Capture file; isolation; recovery \\
    \bottomrule
  \end{tabular}
  }
\end{table}
 
\begin{table}[t]
  \caption{Evaluation results.}
  \label{tab:results}
  \centering
  \scriptsize
  \setlength{\tabcolsep}{2pt}
  \resizebox{\columnwidth}{!}{%
  \begin{tabular}{@{}lcccccc@{}}
    \toprule
    & \multicolumn{2}{c}{Raw API} & \multicolumn{2}{c}{GNS3Fy} & \multicolumn{2}{c}{Harness (ours; vs.\ Raw / GNS3Fy)} \\
    \cmidrule(lr){2-3}\cmidrule(lr){4-5}\cmidrule(l){6-7}
    Task & Time (s) & Tok. (K) & Time (s) & Tok. (K) & Time (s) & Tok. (K) \\
    \midrule
    T1 & 392.2 & 1366.8 & 455.1 & 1415.7 & \textbf{273.4} ($\downarrow$30.3\% / $\downarrow$39.9\%) & \textbf{318.9} ($\downarrow$76.7\% / $\downarrow$77.5\%) \\
    T2 & 756.8 & 2398.6 & 720.6 & 1345.1 & \textbf{604.7} ($\downarrow$20.1\% / $\downarrow$16.1\%) & \textbf{481.8} ($\downarrow$79.9\% / $\downarrow$64.2\%) \\
    T3 & 986.4 & 3014.9 & 948.0 & 2261.8 & \textbf{650.1} ($\downarrow$34.1\% / $\downarrow$31.4\%) & \textbf{677.8} ($\downarrow$77.5\% / $\downarrow$70.0\%) \\
    T4 & 1809.0 & 4066.7 & 1197.5 & 3523.0 & \textbf{571.2} ($\downarrow$68.4\% / $\downarrow$52.3\%) & \textbf{548.4} ($\downarrow$86.5\% / $\downarrow$84.4\%) \\
    \midrule
    Avg. & 986.1 & 2711.7 & 830.3 & 2136.4 & \textbf{524.8} ($\downarrow$46.8\% / $\downarrow$36.8\%) & \textbf{506.7} ($\downarrow$81.3\% / $\downarrow$76.3\%) \\
    \bottomrule
  \end{tabular}
  }
  \vspace{0.3ex}
  \parbox{0.98\columnwidth}{\scriptsize \emph{Note:} Means over five runs per task; tokens denote total tokens ($\times 10^3$). For Harness, parenthesized values mark reduction vs.\ Raw API / vs.\ GNS3Fy. \textbf{Bold} indicates the best result per row---Harness wins on every task on both metrics.}
  \vspace{-0.3cm}
\end{table}

Our Harness leads on every task and metric: on average, baselines take $1.88\times$ / $1.58\times$ the wall-clock time of Harness, and Harness cuts token use by 81\% / 76\% versus Raw API / GNS3Fy. The lead widens with task complexity: from T1 to T4, the time ratio grows from $1.43\times$ / $1.66\times$ to $3.17\times$ / $2.10\times$ and token reduction from 77\% / 77\% to 87\% / 84\%.
 
\section{Conclusion}
 
Network experiment automation requires agents to act in grounded, evolving system states. Our preliminary evidence shows the Harness replacing low-level trial-and-error with disciplined execution, task-aligned skills, and evidence-backed feedback. The same design can extend to other emulators and testbeds as skills accumulate from execution traces.
Recent automated research systems such as FARS\footnote{\url{https://analemma.ai/fars}} close the loop of ideation, planning, experimentation, and writing, yet remain bounded by software-only experiments. We see a stable, verifiable execution layer as the missing piece for extending agent-driven research from AI4AI to AI for Networking, and toward scalable autonomous experimentation in networking.

\begin{acks}
This work was supported in part by the National Natural Science Foundation of China under Grant 62132009 and under Grant 62221003. It was also supported in part by Zhongguancun Laboratory.
The authors used Claude 4.7 for language editing and GPT 5.5 to help implement the evaluated harness and the experiment code. All systems were designed by the authors, who reviewed and verified the AI-assisted code and results and take full responsibility for the content.
\end{acks}

\bibliographystyle{ACM-Reference-Format}
\bibliography{references}
 
\end{document}